\documentclass[aps,prd,floats,floatfix,preprintnumbers,superscriptaddress,nofootinbib]{revtex4-2}

\usepackage{graphicx} 
\usepackage{epstopdf} 
\usepackage{dcolumn}
\usepackage{amssymb}
\usepackage{amsmath}
\usepackage[hidelinks]{hyperref}
\usepackage{color}
\usepackage{xcolor,colortbl}
\usepackage[utf8]{inputenc}
\usepackage{slashed}

\newcommand{\be}{\begin{equation}}
\newcommand{\ee}{\end{equation}}

\newcommand{\rmd}{\mathrm{d}}
\newcommand{\rme}{\mathrm{e}}
\newcommand{\rmi}{\mathrm{i}}

\newcommand{\calP}{\mathcal{P}}

\newcommand{\zonp}{\boldsymbol{z}_{1}}
\newcommand{\ztwp}{\boldsymbol{z}_{2}}
\newcommand{\aperp}{\boldsymbol{a}}

\newcommand{\ellp}{\boldsymbol{\ell}}

\newcommand{\xp}{\boldsymbol{x}}
\newcommand{\yp}{\boldsymbol{y}}
\newcommand{\yonp}{\boldsymbol{y}_{1}}
\newcommand{\ytwp}{\boldsymbol{y}_{2}}

\newcommand{\qp}{\boldsymbol{q}_{\perp}}

\newcommand{\konp}{\boldsymbol{k}_{1}}
\newcommand{\ktwp}{\boldsymbol{k}_{2}}

\newcommand{\pd}{\partial}

\begin{document}
\preprint{ZTF-EP-26-16}

\title{Gluon helicity correlations in double parton distributions at small-$x$}

\author{Sanjin Beni\' c}
\affiliation{Department of Physics, Faculty of Science, University of Zagreb, Bijenička c.~32, 10000 Zagreb, Croatia}
\author{Davor Horvati\' c}
\affiliation{Department of Physics, Faculty of Science, University of Zagreb, Bijenička c.~32, 10000 Zagreb, Croatia}
\author{Boris \v Sari\' c}
\affiliation{Department of Physics, Faculty of Science, University of Zagreb, Bijenička c.~32, 10000 Zagreb, Croatia}
\author{Tomoya Uji}
\affiliation{Department of Physics, The University of Tokyo, 7-3-1 Hongo, Bunkyo-ku, Tokyo 113-0033, Japan}

\begin{abstract}

We calculate the helicity double parton distribution (DPDF) of gluons at small-$x$ for all possible color representations of a gluon pair. We find helicity DPDF is realized in the strict eikonal limit in the color correlated asymmetric representations: $8^A$ and $10$ of the gluon pair at the distance $\yp$. For $8^A$ we find a linear relationship with the Weizs\" acker-Williams transverse momentum distribution (TMD) at small-$x$ while for $10$ the result contains also terms that are quadratic in the gluon TMD. Model calculation suggest strong helicity correlations within a region of the order of $|\yp| \sim 1/Q_S$ with $Q_S$ being the saturation scale.   

\end{abstract}

\maketitle

\section{Introduction}

Double parton distribution functions (DPDFs) \cite{Diehl:2011yj,Manohar:2012pe,Panjsheeri:2024ysh} are a window into partonic correlations and in this way consider the proton as a many-body state that would reveal richer phenomena beyond the ordinary single parton distributions. The two partons can have correlations in momentum, helicity, orbital angular momentum, color, and so on. In this work we are particularly interested in the gluon helicity DPDF $f_{\Delta g \Delta g}(x_1,x_2,\yp)$ which encodes the correlations between helicity of two gluons carrying momenta fractions $x_{1,2}$ of the proton when separated by a transverse distance $\yp$.

At small-$x$ the number of partons, and in particular gluons, rises strongly, and the Color Glass Condensate is hypothesized to eventually form where the gluon density would saturate. Such an extreme state is a natural environment to explore gluonic correlations via the DPDFs. Parton correlations at small-$x$ have been extensively studied in the context of high multiplicity events and flow, see e.~g.~\cite{Kovner:2010xk,Kovner:2011pe,Dumitru:2014vka,Lappi:2015vha,Lappi:2015vta,Hagiwara:2017ofm,Shi:2020djm,Benic:2025xpg}. Double gluon distribution at small-$x$ was considered in \cite{Golec-Biernat:2015aza,Elias:2017flu}. From the perspective of transverse momentum broadenings \cite{Luo:1993ui,Guo:1998rd,Kang:2008us}, connections between small-$x$ and the DPDFs have been recently explored in \cite{Fu:2023jqv,Fu:2024sba}. Gluon DPDFs can be accessed via double open charm \cite{Echevarria:2015ufa}, quarkonium production \cite{Boussarie:2018zwg} or with forward double Drell-Yan \cite{Diehl:2011yj,Kasemets:2012pr,Buffing:2017mqm}. The small-$x$ approach was focused on the color singlet unpolarized DPDF. In this work we study for the first time helicity DPDF taking into account all possible color correlations between the gluons.

While single parton helicity relies on polarizing the proton we can have helicity DPDF even for unpolarized proton \cite{Diehl:2011yj}. At the small-$x$, the gluons are linearly polarized \cite{Metz:2011wb,Dominguez:2011br}, while ordinary helicity PDF enters at the subeikonal level \cite{Kovchegov:2015pbl,Hatta:2016aoc,Cougoulic:2022gbk}. Intuitively, the eikonal gluon cascade cannot transfer helicity from the proton to the small-$x$ gluon. However, this result says nothing about the mutual helicity correlations which may exist between a pair of small-$x$ gluons themselves. For this reason we are motivated to calculate helicity DPDF of gluons. We start by formulating both the double transverse momentum distribution (DTMD) and the resulting DPDF at small-$x$ to realize a representation in terms of the familiar small-$x$ Weizs\" acker-Williams (WW) gluon fields \cite{McLerran:1993ni,McLerran:1993ka}. Our main observation is that the helicity DPDF exist in the color asymmetric representations $8^A$ and $10$ \cite{Mekhfi:1985dv,Diehl:2011yj} in the strict eikonal limit. By contrast to the color singlet representations these are determined by correlations between the small-$x$ gluons and controlled by the saturation scale $Q_S$. At large $N_c$, the $8^A$ helicity DPDF is given in terms of ordinary TMD while the $10$ helicity DPDF is found to be described by products of TMDs. Using the McLerran-Venugopalan (MV) model \cite{McLerran:1993ka,McLerran:1993ni} we estimate helicity correlations to be of the order of 10\% percent with respect to the unpolarized DPDF in a proton, scaling as $\sim 1/A$ for a heavy nuclei, and with a power-law behaviors $\sim 1/\yp^4$ at $|\yp| \gg 1/Q_S$. 

\section{Formulation}
Our starting point is the double transverse momentum distribution (DTMD) for gluons \cite{Buffing:2017mqm}
\be
\begin{split}
F_{aa',bb'}^{ii',jj'}(x_1,x_2,\konp,\ktwp,\ellp) & = 2P^+ (x_1 P^+)^{-1} (x_2 P^+)^{-1} \int \frac{\rmd z_1^-}{2\pi}\frac{\rmd z_2^-}{2\pi}\int \rmd y^- \rme^{\rmi (x_1 z_1^- + x_2 z_2^-)P^+}\\
&\times \int \frac{\rmd^2 \zonp}{(2\pi)^2}\frac{\rmd^2 \ztwp}{(2\pi)^2}  \int \rmd^2 \yp\rme^{-\rmi \ellp\cdot\yp}\rme^{-\rmi\konp\cdot\zonp -\rmi \ktwp\cdot\ztwp}\\
& \times\langle P | F^{j'+}_{b'}(y - z_2/2) F_b^{j+}(y+z_2/2) F^{i'+}_{a'}(-z_1/2)F^{i+}_{a}(z_1/2)|P\rangle\,.
\end{split}
\label{eq:starting}
\ee
Here $\konp$ and $\ktwp$ are intrinsic parton momenta, and $\ellp$ is the imbalance momentum between the gluon pair and its Fourier conjugate is their transverse distance $\yp$. The longitudinal integrals extend to $\pm \infty$. The DPDF is obtained by integrating over the intrinsic partonic momenta $\konp$ and $\ktwp$
\be
F_{aa', bb'}^{ii',jj'}(x_1,x_2,\ellp) = \int\rmd^2 \konp\rmd^2 \ktwp F_{aa', bb'}^{ii',jj'}(x_1,x_2,\konp,\ktwp,\ellp)\,.
\label{eq:dpdf1}
\ee
We keep the helicity indices ($ij$,$i'j'$) and the color indices ($ab$,$a'b'$) explicit and project later onto the helicity DPDF per color sector. Unlike the ordinary PDFs, DPDFs contain much richer color structure as overall color singlet can be obtained in multiple ways. This will be made explicit further on, after we supply gauge links to make (\ref{eq:starting}) gauge invariant.

Using translational invariance, we shift all fields by a fixed $(a^-,\aperp)$. At small-$x$ we can drop the longitudinal phases $\rme^{\rmi(x_1 z_1^- + x_2 z_2^-)P^+} \to 1$ and find  
\be
\begin{split}
F^{ii', jj'}_{aa', bb'}(x_1,x_2,\konp,\ktwp,\ellp) & = \frac{4}{x_1 x_2 (2\pi)^6} \int\rmd y_1^-\rmd y_2^-\rmd y'^-_1\rmd y'^-_2\int\rmd^2\yonp\rmd^2\ytwp\rmd^2\yonp'\rmd^2\ytwp'\\
&\times\rme^{-\rmi(\konp - \ellp/2)\cdot\yonp + \rmi(\konp + \ellp/2)\cdot\yonp' - \rmi(\ktwp + \ellp/2)\cdot\ytwp + \rmi(\ktwp - \ellp/2)\cdot\ytwp'}\left\langle F_{b'}^{j'+}(y'_2)F_b^{j+}(y_2)F_{a'}^{i'+}(y'_1)F_a^{i+}(y_1)\right\rangle\,,
\end{split}
\label{eq:smallxF1}
\ee
where $\langle\cdots\rangle = \langle P |\cdots| P\rangle/\langle P|P\rangle$ and $\langle P|P\rangle = 2P^+ \int \rmd a^- \rmd^2 \aperp$.

Now we supply adjoint gauge links $W$ for each gauge field as $F^{i+}_a(y) \to W_{ab} F_b^{+i}(y)$. We restrict to the case where each $W$ in the correlator extends to light-cone $-\infty$\footnote{We have checked that in case all gauge links point to $+\infty$ leads to the same result modulo odderon-type contributions, where a sign change follows from time reversal.}. In the covariant gauge and small-$x$ the transverse pieces drop out \cite{Dominguez:2011wm} and the gauge link is simply $W = U_{\yp}[-\infty,y^-]$ where 
\be 
U_{\yp}[a^-,b^-] = \calP \exp\left[-\rmi g \int_{b^-}^{a^-} d y^- A^+_c(y) T_c\right]\,,
\ee
is the adjoint Wilson line along the light cone from $b^-$ to $a^-$ and with $\yp$ fixed. $T_c$ is the adjoint generator with $(T_c)_{ab} = - \rmi f_{cab}$.   
We push the light-cone integrals in \eqref{eq:smallxF1} onto the gauge fields 
and by basic manipulations \cite{Dominguez:2011wm,Boer:2018vdi} (see also App.~B in \cite{Marquet:2017xwy}) we have
\be
\int\rmd y^- U_{\yp}[-\infty,y^-]_{ab} F_b^{i+}(y) = \frac{\rmi}{gN_c} {\rm tr}\left[T_a U^\dag(\yp)\partial^i U(\yp)\right] \equiv \frac{\rmi}{g}\alpha^i_a(\yp)\,,
\ee
where $U(\yp) = U_{\yp}[\infty,-\infty]$ is the infinite Wilson line. The result gives the small-$x$ transverse gluon \cite{McLerran:1993ni,McLerran:1993ka} $A_a^i(x^-,\xp) \sim \theta(x^-)\alpha^i_a(\xp)$ in terms of the adjoint gauge links. With the relation $V t_a V^\dag = t_b U_{ba}$ for the semi-infinite link this formula can be matched onto a similar relation, but using fundamental gauge links $V_{\yp}[a^-,b^-]$ leading to the familiar result \cite{McLerran:1993ni,McLerran:1993ka}
\be
\alpha^i(\yp) = V^\dag(\yp)\partial^i V(\yp)\,,
\label{eq:alph}
\ee
where $V(\yp) = V_{\yp}[\infty,-\infty]$ and $\alpha^i_a(\yp) = 2{\rm tr}[t_a \alpha^i(\yp)]$.

The above steps lead to the following master formula for the DTMD at small-$x$
\be
\begin{split}
x_1 x_2 F^{ii',jj'}_{aa',bb'}(x_1,x_2,\konp,\ktwp,\ellp) & = \frac{1}{\alpha_S^2}\int\frac{\rmd^2 \yonp}{(2\pi)^2}\frac{\rmd^2 \yonp'}{(2\pi)^2}\frac{\rmd^2 \ytwp}{(2\pi)^2}\frac{\rmd^2 \ytwp'}{(2\pi)^2} \rme^{-\rmi(\konp - \ellp/2)\cdot\yonp + \rmi(\konp + \ellp/2)\cdot\yonp' - \rmi(\ktwp + \ellp/2)\cdot\ytwp + \rmi(\ktwp - \ellp/2)\cdot\ytwp'}\\
&\times\left\langle \alpha^{j'}_{b'}(\ytwp')\alpha^{j}_{b}(\ytwp)\alpha^{i'}_{a'}(\yonp')\alpha^{i}_{a}(\yonp)\right\rangle\,.
\label{eq:dtmd}
\end{split}
\ee
Integrating over the $\konp$ and $\ktwp$ as in \eqref{eq:dpdf1} we obtain the gluon DPDF at small-$x$
\be
x_1 x_2 F^{ii',jj'}_{aa',bb'}(x_1,x_2,\ellp) = \frac{1}{\alpha_S^2}\int\frac{\rmd^2 \yonp}{(2\pi)^2}\frac{\rmd^2 \ytwp}{(2\pi)^2} \rme^{\rmi\ellp\cdot(\yonp-\ytwp)} \left\langle \alpha^{j'}_{b'}(\ytwp)\alpha^{j}_{b}(\ytwp)\alpha^{i'}_{a'}(\yonp)\alpha^{i}_{a}(\yonp)\right\rangle\,.
\label{eq:dpdf}
\ee
It immediately follows that the color and the gluon helicity index are intertwined: the symmetric/antisymmetric projections of a local bilinear $\alpha_{a'}^{i'}(\yp)\alpha^i_a(\yp)$ in the helicity space must be reflected in color space. This is special to small-$x$, arising after the integrations over the longitudinal coordinates. The small-$x$ results \eqref{eq:dtmd} and \eqref{eq:dpdf} connect (via \eqref{eq:alph}) to an octupole of Wilson lines \cite{Shi:2017gcq,Fukushima:2017mko,Dusling:2017aot}.

\section{Double helicity PDFs}

The helicity DPDF follows from an asymmetric projection $\sim \rmi \epsilon^{ii'} \rmi \epsilon^{jj'} F_{aa',bb'}^{ii,jj'}(x_1,x_2,\ellp)$. As we have seen, at small-$x$ this must also enforce an asymmetric projection in color. This implies that the helicity DPDF in the common color singlet (1) sector $\sim \delta^{aa'}\delta^{bb'}$ vanishes at small-$x$. The full set of color channels consists of the singlet (1), two octets ($8^A$ and $8^S$), a decuplet and its complex conjugate (10 and $\overline{10}$) and the 27-representation \cite{Mekhfi:1985dv,Diehl:2011yj}. In this notation all possible representations $R$ of two gluons are labeled and for the DPDF projected to an overall color singlet as $R\otimes \overline{R} = 1 \oplus \cdots$. Out of these representations only the $8^A$ and the $10$ are asymmetric in color.

Helicity DPDF in the $8^A$ channel is defined according to the following projection \cite{Diehl:2011yj}
\be
{}^A\! f_{\Delta g\Delta g}(x_1,x_2,\ellp) = \rmi\epsilon^{ii'}\rmi\epsilon^{jj'}\left(-\frac{\sqrt{8}}{3} f_{aa'c} f_{bb'c}\right)  F_{aa',bb'}^{ii',jj'}(x_1,x_2,\ellp)\,.
\ee
Since $f_{aa' c} \alpha^i_a(\yp)\alpha^{i'}_{a'}(\yp) = -2\rmi {\rm tr}(t_c [\alpha^i(\yp),\alpha^{i'}(\yp)])$, this can be written as a product of commutators of the WW gluons. Next, it is easy to show
\be
-[\alpha^i(\yp),\alpha^{i'}(\yp)] = \partial^i \alpha^{i'}(\yp) - \partial^{i'}\alpha^i(\yp) = \epsilon^{ii'}\epsilon^{kl}\partial^k \alpha^l(\yp)\,,
\label{eq:pure}
\ee
which is simply the statement that $\alpha^i(\yp)$ is a pure gauge field. Then
\be
f_{aa' c} \alpha^i_a(\yp)\alpha^{i'}_{a'}(\yp) = 2\rmi \epsilon^{ii'}\epsilon^{kl}\partial^k{\rm tr}(t_c \alpha^l(\yp)) = \rmi \epsilon^{ii'}\epsilon^{kl}\partial^k \alpha^l_c(\yp)\,,
\ee
leading to
\be
\epsilon^{ii'}\epsilon^{jj'} f_{aa'c}f_{bb'c}\left\langle \alpha^{j'}_{b'}(\ytwp)\alpha^{j}_{b}(\ytwp)\alpha^{i'}_{a'}(\yonp)\alpha^{i}_{a}(\yonp)\right\rangle = - 4\epsilon^{kl}\epsilon^{mn}\left\langle \partial^{k}\alpha_a^{l}(\yonp)\partial^{m}\alpha_a^{n}(\ytwp) \right\rangle\,.
\ee
Integrating by parts we find
\be
\begin{split}
x_1 x_2 {}^A\! f_{\Delta g\Delta g}(x_1,x_2,\ellp) & = -\frac{8\sqrt{2}}{3\alpha_S^2}(\ellp^2\delta^{ij} - \ell^i \ell^j)\int\frac{\rmd^2 \yonp}{(2\pi)^2}\frac{\rmd^2 \ytwp}{(2\pi)^2}\rme^{\rmi \ellp\cdot(\yonp - \ytwp)}\left\langle \alpha^i_a(\yonp)\alpha_a^j(\ytwp)\right\rangle\\
& = \frac{8\sqrt{2} S_\perp}{3\alpha_S}(\ellp^2\delta^{ij} - \ell^i \ell^j) xG_{WW}^{ij}(x,\ellp) = \frac{4\sqrt{2} S_\perp}{3\alpha_S}\ellp^2\Big[x G_{WW}(x,\ellp) - x h_{WW}(x,\ellp)\Big]\,,
\end{split}
\label{eq:8A}
\ee
where $x_1\approx x_2 = x$ with $xG_{WW}^{ij}(x,\ellp)$ being nothing but the WW TMD \cite{Dumitru:2018kuw}
\be
\begin{split}
x G^{ij}_{WW}(x,\ellp) & = -\frac{2}{\alpha_S S_\perp}\int\frac{\rmd^2 \yonp}{(2\pi)^2}\frac{\rmd^2 \ytwp}{(2\pi)^2}\rme^{\rmi\ellp\cdot(\yonp-\ytwp)}\left\langle {\rm tr}\left[\alpha^i(\yonp)\alpha^j(\ytwp)\right]\right\rangle\,,\\
& = \frac{1}{2} \delta^{ij} x G_{WW}(x,\ellp) + \left(\frac{\ell^i \ell^j}{\ellp^2} - \frac{1}{2}\delta^{ij}\right)x h_{WW}(x,\ellp)\,,
\end{split}
\ee
and $G_{WW}(x,\ellp)$ and $h_{WW}(x,\ellp)$ are TMDs for unpolarized and linearly polarized gluons, respectively, while $S_\perp$ is the hadron transverse area. 

The obtained result proves that even though eikonal gluon is linearly polarized and there is no net helicity, we can have helicity correlations at small-$x$. This may appear counterintuitive because helicity is out-of-phase mixture: $|\varepsilon^\pm\rangle =  (|\varepsilon^1\rangle \pm \rmi |\varepsilon^2\rangle)/\sqrt{2}$ of the linear polarizations $|\varepsilon^1\rangle = (1,0)$ and $|\varepsilon^2\rangle = (0,1)$. It is legitimate to ask how does this phase emerge? In color singlet case it is not possible, but in $8^A$ \textit{the phase can be supplied by the color charge itself}. Helicity in the $8^A$ representation can be understood as a state of the joint color-helicity operator $(S^z)^{ij} (T_a)_{bc} \sim \epsilon^{ij} f_{abc}$, where $T_a$ is the adjoint generator. This is simplest to illustrate for the case $N_c = 2$. The small-$x$ gluon field $\alpha^i_a(\yp)$ is a real $3\times 2$ matrix in color-helicity space and so it can be diagonalized as $\alpha^i_a = O^{ik} s_k R_{ak}$ (see e.~g.~\cite{Nielsen:2012yss}) where $O$ and $R$ are $2\times 2$ and $3\times 3$ rotation matrices, respectively. In this basis we can form a gluon state as $|\psi\rangle = s_1|\varepsilon^1\rangle|c^1\rangle + s_2|\varepsilon^2\rangle|c^2\rangle$, where $|c^a\rangle$ is a color vector. We now quantize the charge along $\boldsymbol{T}\cdot \boldsymbol{n}$, with $\boldsymbol{n} = (-\sin\theta,0,\cos\theta)$, $\cos\theta = s_2 /s_1$, which gives $|c^{\mp},\boldsymbol{n} \rangle = (\cos\theta |c_1\rangle + \sin\theta |c_3\rangle \mp\rmi |c_2\rangle)/\sqrt{2}$ and so we immediately find
\be
\langle c^\mp,\boldsymbol{n} |\psi\rangle = \frac{s_2}{\sqrt{2}}\left(|\varepsilon^1\rangle \pm \rmi |\varepsilon^2\rangle\right)\,,
\label{eq:helic}
\ee
demonstrating our point. Of course, when averaged over the hadron states, $\langle S^z T_a\rangle$ itself is impossible because of color gauge invariance, but we can have $\langle S^z T_a S^z T_a\rangle \neq 0$ in general and this can survive at small-$x$ \footnote{In general kinematics the gluon field $\int\rmd y^- \rme^{-\rmi xP^+ y^-}A^i_a(y)$ becomes complex by the longitudinal phase which is, roughly speaking, one of the sources for parton helicity at the subeikonal level.}.

According to \eqref{eq:8A}, the $8^A$ {\it double} gluon helicity correlation is given in terms of {\it single} TMDs. Intuitively, this special occurrence is thanks to the pure gauge condition for the $8^A$ representation \eqref{eq:pure}. The resulting field $\epsilon^{ij}\partial^i \alpha^j_a(\yp)$ considers gluons polarized perpendicular to $\ellp$ which is naturally captured by the difference $\sim G_{WW}(x,\ellp) - h_{WW}(x,\ellp)$. In the dilute regime $|\ellp| \gg Q_S$, we have $h_{WW}(x,\ellp) = G_{WW}(x,\ellp)$ \cite{Metz:2011wb} and so the $8^A$ DPDF is a genuine saturation effect.

Next, lets consider the color channel $10$. The defining projection is \cite{Diehl:2011yj}
\be
{}^{10}\! f_{\Delta g\Delta g}(x_1,x_2,\ellp) = (\rmi\epsilon^{ii'}\rmi\epsilon^{jj'})\left(\frac{2}{\sqrt{10}}t_{10}^{aa',bb'}\right)^*  F_{aa',bb'}^{ii',jj'}(x_1,x_2,\ellp)\,,
\ee
where $t_{10}^{aa',bb'} = \delta^{ab}\delta^{a'b'} - \delta^{ab'}\delta^{a'b} - \frac{2}{3}f^{aa' c}f^{bb' c} - \rmi (d^{abc}f^{a' b' c} + f^{abc} d^{a' b' c})$. The $ff$ term will give the WW TMD from above, so we only need to work on the $\delta\delta$ and the $df + fd$ terms. For the $\delta\delta$ terms we have
\be
\begin{split}
\epsilon^{ii'}\epsilon^{jj'} &\big[\alpha^i_a(\yonp)\alpha^j_a(\ytwp) \alpha_{a'}^{i'}(\yonp)\alpha_{a'}^{j'}(\ytwp) - \alpha^i_a(\yonp)\alpha^{j'}_a(\ytwp)\alpha_{a'}^{i'}(\yonp)\alpha_{a'}^{j}(\ytwp)\big]\\
& = 2\epsilon^{ii'}\epsilon^{jj'}\alpha^i_a(\yonp)\alpha^j_a(\ytwp)\alpha_{a'}^{i'}(\yonp)\alpha_{a'}^{j'}(\ytwp) = 8\epsilon^{ii'}\epsilon^{jj'}{\rm tr}\left[\alpha^i(\yonp)\alpha^j(\ytwp)\right]{\rm tr}\left[\alpha^{i'}(\yonp)\alpha^{j'}(\ytwp)\right]\,.
\end{split}
\ee
where the first equality follows from antisymmetry of the helicity indices. For the $df + fd$ term first note that the helicity projected correlator is asymmetric in $aa'$ and $bb'$. Relabel $a'\leftrightarrow a$, $b'\leftrightarrow b$ and then $df + fd = 2df$. Then we use $d_{abc}f_{a'b'c} = - 2\rmi {\rm tr}\left(\{t_a,t_b\}[t_{a'},t_{b'}]\right)$ and obtain
\be
4\epsilon^{ii'}\epsilon^{jj'} {\rm tr}\left(\left\{\alpha^i(\yonp),\alpha^j(\ytwp)\right\}\left[\alpha^{i'}(\yonp),\alpha^{j'}(\ytwp)\right]\right) = 8\epsilon^{ii'}\epsilon^{jj'}{\rm tr}\left[\alpha^i(\yonp)\alpha^j(\ytwp)\alpha^{i'}(\yonp)\alpha^{j'}(\ytwp)\right]\,.
\ee
which follows from cyclicity of the trace. Combining all results, we find
\be
\begin{split}
x_1 x_2 {}^{10}\! f_{\Delta g\Delta g}(x_1,x_2,\ellp) & = - \frac{16}{\sqrt{10}\alpha_S^2}\int\frac{\rmd^2 \yonp}{(2\pi)^2}\frac{\rmd^2 \ytwp}{(2\pi)^2}\rme^{\rmi\ellp\cdot(\yonp-\ytwp)}\epsilon^{ii'}\epsilon^{jj'}\\
& \times\Big\langle{\rm tr}\left[\alpha^i(\yonp)\alpha^{j}(\ytwp)\right]{\rm tr}\left[\alpha^{i'}(\yonp)\alpha^{j'}(\ytwp)\right] + {\rm tr}\left[\alpha^i(\yonp)\alpha^j(\ytwp)\alpha^{i'}(\yonp)\alpha^{j'}(\ytwp)\right]\\
& + \frac{2}{3}\ell^i\ell^j{\rm tr}\left[\alpha^{i'}(\yonp)\alpha^{j'}(\ytwp)\right] \Big\rangle\,.
\end{split}
\label{eq:hel10}
\ee
We can appreciate this result on the algebraic level similar to the $8^A$ by considering the combination $\epsilon^{ii'} \alpha^i_a(\yp)\alpha^{i'}_{a'}(\yp)$. This is antisymmetric in $aa'$ and so it maps onto the generators of the rotation group $SO(8)$. Out of the total 28 generators in $SO(8)$, the $8^A$ considers the adjoint generators of its subgroup $SU(3)$, while the remaining $20 = 10\oplus \bar{10}$ span the coset $SO(8)/SU(3)$. And so now both the $8^A$ and the $10$ helicity DPDFs can be understood as correlations of $SO(8)$ charge weighted helicity projections.

The second part in \eqref{eq:hel10} turns out to be purely imaginary. To see this, first note that $\alpha^i(\yp)$ is antihermitian $\alpha^{i\dag}(\yp) = - \alpha^i(\yp)$. Then
\be
{\rm tr}\left[\alpha^i(\yonp)\alpha^{j}(\ytwp)\alpha^{i'}(\yonp)\alpha^{j'}(\ytwp)\right]^*  = {\rm tr}\left[\alpha^{j'}(\ytwp)\alpha^{i'}(\yonp)\alpha^j(\ytwp)\alpha^i(\yonp)\right] = {\rm tr}\left[\alpha^i(\yonp)\alpha^{j'}(\ytwp)\alpha^{i'}(\yonp)\alpha^j(\ytwp)\right]\,,
\ee
where the last step follows from cyclicity of the trace. The indices $j\leftrightarrow j'$ become swapped in the complex conjugation and so the real part must be symmetric under $j\leftrightarrow j'$ and the imaginary is antisymmetric. By projecting onto helicity via $\epsilon^{jj'}$ we pick up only the imaginary part. This is an odderon-type correlation, and we will drop it because we assume odderon is small. The $10$ and $\overline{10}$ helicity DPDFs will thus coincide in the MV model we use below. For the first term we use large $N_c$ to write it as a product over averages of each trace. The final result is
\begin{align}
x_1x_2{}^{10}\! f_{\Delta g\Delta g}(x_1,x_2,\ellp)
&=-\frac{8\pi^2 S_\perp}{\sqrt{10}}\int\rmd^2 \qp\bigg\{xG_{WW}(x,\qp)xG_{WW}(x,\ellp-\qp)
\nonumber\\
&-xh_{WW}(x,\qp)xh_{WW}(x,\ellp-\qp)
\bigg[\frac{2\big[\qp\cdot(\ellp-\qp)\big]^2}{\qp^2(\ellp-\qp)^2}-1\bigg]\bigg\}
\nonumber\\
&+\frac{8S_\perp\ellp^2}{3\sqrt{10}\alpha_S}\Big[xG_{WW}(x,\ellp)-xh_{WW}(x,\ellp)\Big]\,.
\label{eq:helic10}
\end{align}

It is useful to contrast our main results \eqref{eq:8A} and \eqref{eq:helic10} to the singlet DPDFs for which a rough estimate is in terms of a products of GPDs \cite{Diehl:2011yj}: the unpolarized singlet DPDF $ {}^1\! f_{gg}(x_1,x_2,\ellp) \approx H^g(x_1,\ellp)H^g(x_2,\ellp)$ is a product of the unpolarized gluon GPD $H^g$, (same result follows from small-$x$, using the large $N_c$ approximation) where $\ellp$ takes the role of the momentum transfer between the gluon pairs and hence is tied to the geometry of the hadron. In the color correlated sector, by contrast we find TMDs and $\ellp$ takes a completely different and dynamical role as intrinsic momentum. In position space this carries the information on the range over which color can be extended.

\section{Model results}

For numerical computations it is convenient to consider DPDFs in position space, so lets switch from $\ellp$ to $\yp$, where $\yp = \yonp - \ytwp$. Using the position space WW TMDs \cite{Dominguez:2011br,Metz:2011wb} we have
\be
\begin{split}
x_1 x_2 {}^A\! f_{\Delta g\Delta g}(x_1,x_2,\yp) & = \frac{8\sqrt{2} S_\perp}{3\alpha_S}\left(\pd^i \pd^j - \delta^{ij}\boldsymbol{\nabla}^2\right)\left[\frac{1}{2}\delta^{ij} x G_{WW}(x,\yp) + \left(\frac{y^i y^j}{\yp^2} - \frac{1}{2}\delta^{ij}\right)x h_{WW}(x,\yp)\right]\,,\\
x_1x_2{}^{10}\! f_{\Delta g\Delta g}(x_1,x_2,\yp) & =-\frac{8\pi^2S_\perp}{\sqrt{10}}\left[\left(xG_{WW}(x,\yp)\right)^2-\left(xh_{WW}(x,\yp)\right)^2\right]\\
&+\frac{16S_\perp}{3\sqrt{10}\alpha_S}\left(\partial^i\partial^j-\delta^{ij}\boldsymbol{\nabla}^2\right)\left[\frac{1}{2}\delta^{ij}xG_{WW}(x,\yp)+\left(\frac{y^iy^j}{\yp^2}-\frac{1}{2}\delta^{ij}\right)xh_{WW}(x,\yp)\right].
\end{split}
\ee
In the MV model \cite{Dominguez:2011br,Metz:2011wb}
\be
\begin{split}
& x G_{WW}(x,\yp)=\frac{N_c^2-1}{N_c}\frac{1}{4\pi^2\alpha_S}\frac{\Gamma'' + \frac{\Gamma'}{|\yp|}}{\Gamma}\left(1-\rme^{-\Gamma}\right)\,,\\
& x h_{WW}(x,\yp) = \frac{N_c^2 - 1}{N_c} \frac{1}{4\pi^2\alpha_S}\frac{\Gamma'' - \frac{\Gamma'}{|\yp|}}{\Gamma}\left(1-\rme^{-\Gamma}\right)\,,
\end{split}
\label{eq:MV}
\ee
where $\Gamma(\yp)$ is the conventional two-point correlator $\Gamma(\yp) = \frac{Q_{S,0}^2}{m^2}\left[1 - m|\yp| K_1(m|\yp|)\right]$. $Q_{S,0}$ is the initial gluon saturation scale and $Q_{S,0}^2 = \alpha_S N_c \mu^2$, with $\mu^2$ being the MV model parameter and $m$ is an infrared cutoff. In numerical computation we use running coupling prescription from \cite{Lappi:2017skr} $\alpha_S \to \alpha_S/\log\left(\frac{4\rme^{-2\gamma_E}}{m^2\yp^2}+\rme\right)$ by which $xh_{WW} \to 0$ and $x G_{WW} \to (N_c^2 - 1) Q_{S,0}^2/(N_c 4\pi^2 \alpha_S)$ at $|\yp| \to 0$. The saturation scale for the proton defined through the fundamental dipole $\frac{C_F}{N_c}\Gamma(\sqrt{2}/Q_S) \equiv \frac{1}{2}$ is $Q_S = 0.59$ GeV when the parameter $Q_{S,0} = 1$ GeV.

\begin{figure}[htb]
  \begin{center}
  \includegraphics[scale = 0.7]{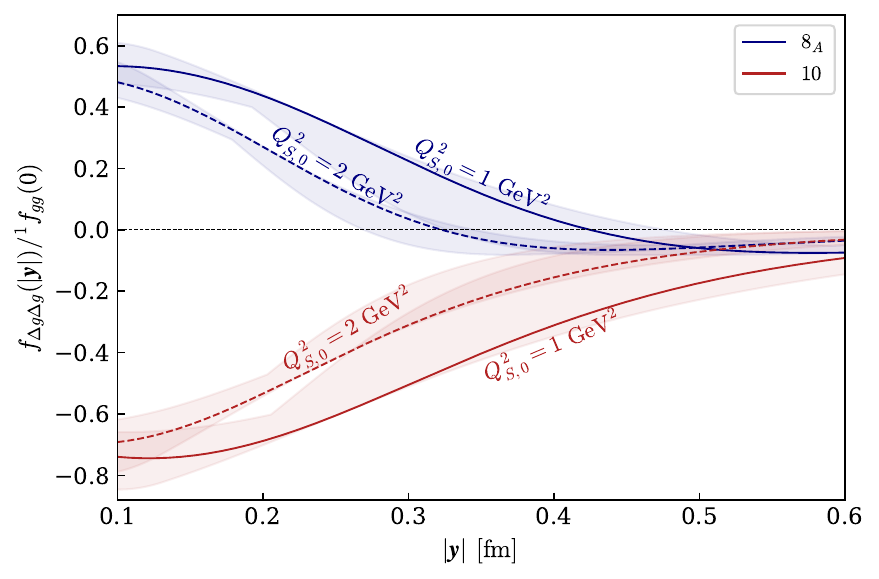}
  \end{center}
  \caption{MV model computation of the helicity DPDF in representations $8^A$ and $10$ for two different values of the saturation scale $Q_{S,0}$ and shown as a function of the distance between the two gluons. The bands show dependence on the IR cutoff, with the width being $[m/2,2m]$, where $m=0.2$ GeV.}
  \label{fig:helic}
\end{figure}

We conventionally normalize the numerical result shown on Fig.~\ref{fig:helic} to the singlet unpolarized DPDF\footnote{The unpolarized DPDF vanishes in the $8^A$ and the $10$ representation.} at $\yp \to 0$ where roughly ${}^1\! f_{gg}(x_1,x_2,\yp\to 0) \approx (2\pi)^2 f_g(x_1)f_g(x_2)/S_\perp \approx (2\pi)^2 S_\perp G_{WW}(x_1,\yp = 0) G_{WW}(x_2,\yp = 0)$. We cut the results at $|\yp| \sim 0.1$ fm - at smaller values of $|\yp|$ we expect the DPDFs would be described in terms of the perturbative splittings \cite{Diehl:2011yj,Diehl:2017kgu} and we use $m = 0.2$ GeV for the IR cutoff with the bands $[m/2,2m]$. 

The MV model predicts numerically large (even more than $50\%$) helicity correlations at $|\yp| \sim 0.1-0.2$ fm. The precise size of this ratio depends on our choice of normalization and on the model, but correlation size of $O(1)$ may not be as surprising since the two gluons appear at the same $x_1 \approx x_2 \to 0$. The numerical result shows a positive helicity correlation for $8^A$ and negative for the $10$ representation and scaling with $|\yp| \sim 1/Q_{S}$ with both falling off to about $10\%$ of ${}^1\!f_{gg}$ at $|\yp| \sim 0.5$ fm.   The helicity correlations become weaker by increasing the magnitude of the saturation scale. The large $|\yp|$ region of color correlated DPDFs is sensitive to Sudakov logs \cite{Mekhfi:1985dv,Buffing:2017mqm,Diehl:2023jje} that would further modify our simple estimates.

The $8^A$ distribution changes sign and this can be easily traced back to the fact that $\int \rmd^2 \yp {}^A\! f_{\Delta g \Delta g}(x_1,x_2,\yp) = 0$ due to the $\ellp^2$ prefactor in \eqref{eq:8A}. On the other hand ${}^{10}\! f_{\Delta g \Delta g}$ is finite after the $\yp$ integral and the ratio is
\be
\frac{\int\rmd^2\yp {}^{10}\! f_{\Delta g \Delta g}(x_1,x_2,\yp)}{\int\rmd^2\yp {}^1\! f_{g g}(x_1,x_2,\yp)} \approx -\frac{2}{\sqrt{10}}\frac{1}{S_\perp G_{WW}^2(x,\yp = 0)}\int\rmd^2 \yp \left[G_{WW}(x,\yp)^2 - h_{WW}(x,\yp)^2\right] \approx -\frac{5.6}{S_\perp Q^2_{S,0}}\,.
\label{eq:intcorr}
\ee
for $m = 0.2$ GeV and $Q^2_{S,0} = 1$ GeV$^2$. The numerical value for a proton target is about $\sim 10\%$. The scaling $1/(S_\perp Q^2_{S,0})$ suggests a strong nuclear suppression $\sim 1/A$ and can be understood as follows. The color singlet is $\int\rmd^2\yp {}^1\! f_{gg}(x_1,x_2,\yp) \sim S_\perp^2 Q_{S,0}^4$ with one power of $S_\perp$ dictated by translation invariance and $S_\perp$ by geometry of the disconnected color contribution $\delta^{aa'}\delta^{bb'}$. The color correlated DPDF is only linear in $S_\perp$ from translation invariance while $\yp$ dependence is controlled by correlations $|\yp| \sim 1/Q_{S,0}$. The numerator thus behaves as $S_\perp Q_{S,0}^2$, leading to the scaling as in \eqref{eq:intcorr}. This is similar to the scaling of the disconnected vs connected diagrams in the so-called glasma graphs, see e.~g. \cite{Dumitru:2008wn,Lappi:2017skr}.
 
\section{Conclusions}

We have calculated helicity DPDF of gluons at small-$x$. Our results demonstrate that helicity correlations between gluons for the $8^A$ and the $10$ color representation at the eikonal level and for unpolarized proton. We have shown that helicity DPDFs can be algebraically understood as charge weighted helicity correlations. An analog of this can be found in nuclear physics, where the Gamow-Teller spin-isospin operator controls the nuclear $\beta$-decays with spin flip.

In case of $8^A$ representation we were able to write helicity DPDF in terms of a difference between the unpolarized and the linearly polarized WW TMD. The helicity DPDF in the 10 representation contains also products of WW TMDs at large $N_c$. Numerical estimates with the MV model show that the helicity DPDFs grow even to few tens of percent in comparison to the unpolarized DPDF when the two gluons become close $|\yp| \sim 0.1-0.2$ fm. Integrated helicity DPDF amounts to about $10\%$ of the unpolarized DPDF. Such strong helicity correlations between gluons close in the parton ladder $x_1 \approx x_2 \to 0$ contrast to the ordinary helicity PDF where the helicity needs to be transferred across a a large rapidity integral to the small-$x$ and is a subeikonal effect. For realistic estimates of the helicity DPDF it will be important to take into account Sudakov suppressions at large $|\yp|$ and perturbative splittings at small $|\yp|$ as well as small-$x$ evolutions.

We have considered special case where all gauge links point to minus light-cone infinity, which would apply to processes like the double Drell-Yan. Already for ordinary TMDs there is additional choice for gauge links, such as dipole-type gauge links \cite{Dominguez:2011wm}, and similar considerations can be explored for the DTMDs where the gauge links can in principle even alternate between $\pm \infty$ in their neighboring transverse positions or contain Wilson loops \cite{Bomhof:2006dp,Boer:2018vdi}.   

Even for the unpolarized DPDFs, the color correlated sector is a natural tool to investigate phenomena such as color domains \cite{Kovner:2010xk,Kovner:2011pe} or fluctuating hotspots \cite{Mantysaari:2016ykx}. It would be interesting to compute DPDFs for linearly polarized gluons at small-$x$. We focused on the helicity DPDFs, but the result \eqref{eq:dpdf} can be applied broadly to study spin fluctuations \cite{Uji:2026qct} at small-$x$ related to the complete spin-spin density matrix \cite{Diehl:2013mla}. Our future works is explicit computations of the density matrix that will extend the recent investigations on entanglements \cite{Dumitru:2023fih,Dumitru:2025bib,Bhattacharya:2024sno,Fucilla:2025kit,Qi:2025onf,Yang:2026rye} by considering spin-spin entanglements of the small-$x$ gluons.

\begin{acknowledgments}
The work of S.~B. and B.~\v S is supported by the institutional project PMF-CROFUND-2026-03.  The work of T.~U. is supported by FoPM, WINGS Program, the University of Tokyo and by Japan Society for the Promotion of Science (JSPS) KAKENHI Grant No. 25K24464.  The authors used Anthropic's Claude Opus 5.5 for checks of the analytical formulas and for proofreading the manuscript.
\end{acknowledgments}

\typeout{}
\bibliography{references_notes}

\end{document}